\documentclass[11pt]{article}

\usepackage[margin=1in]{geometry}
\usepackage[T1]{fontenc}
\usepackage[utf8]{inputenc}
\usepackage{lmodern}
\usepackage{amsmath,amssymb,amsthm}
\usepackage{booktabs}
\usepackage{array}
\usepackage{enumitem}
\usepackage{microtype}
\usepackage{float}
\usepackage{placeins}
\usepackage[hidelinks]{hyperref}

\hypersetup{
  colorlinks=true,
  linkcolor=blue,
  citecolor=blue,
  urlcolor=blue,
  pdftitle={Sandswap: Compute-Disk Decoupled tinyVM Pooling for Millisecond AI Agent Sandboxes},
  pdfauthor={Chaoyi Huang, Gangyi Luo},
  pdfkeywords={AI agents, tinyVM, sandboxing, compute-disk decoupling, virtio-fs, microVM, serverless, isolation}
}

\newtheorem{definition}{Definition}
\newcommand{\cnum}[1]{\textcircled{\scriptsize #1}}

\newcommand{\tinyVM}{tinyVM}
\newcommand{\SandFS}{\texttt{SandFS}}
\newcommand{\Sandswap}{Sandswap}
\newcommand{\Warden}{Warden}
\newcommand{\sandvmm}{\texttt{sandvmm}}

\title{\Sandswap: Compute-Disk Decoupled \tinyVM{} Pooling for Millisecond AI Agent Sandboxes}

\author{Chaoyi Huang \quad Gangyi Luo}
\date{December 2026}

\begin{document}

\maketitle

\begin{abstract}
AI agents do millisecond-scale work between second-scale LLM waits. A bare-metal Claude Code trace makes the mismatch concrete: 54.31\,s of LLM calls, 0.30\,s of exclusive tool execution, and 1.1--1.3\,ms for a Python source-file read or write. Stateful sandbox systems resume a full microVM before such work; published reference figures are $\sim$570\,ms on E2B~\cite{e2b} and $<500$\,ms on Agent Substrate~\cite{substrate}, so over 99\% of compute time can be spent swapping state rather than doing agent work. This report presents \Sandswap{}~\cite{sandswap,blog}, a compute--disk decoupled \tinyVM{} pooling architecture. A \emph{\tinyVM} is not a smaller microVM: it is a stateless, hardware-isolated execution slot that runs a custom-hardened Linux kernel but has no persistent disk and only a PID 1 \Warden{} at rest. \Sandswap{} keeps a resident clean \tinyVM{} pool and hot-swaps each agent's \SandFS{} (the agent's rootfs) through virtio-fs. Warm gateway P95 is 0.88--0.96\,ms, cold P95 is 1.99--2.19\,ms, and asynchronous swap-out is $\sim$3.1\,ms; one \tinyVM{} reaches up to 183 reuses/s under ideal pacing and 50--100 agent reuses/s under realistic traffic~\cite{load}. In the bare-metal Claude Code run~\cite{claude}, \Sandswap-layer overhead is 8.2\,ms across six sandbox calls, a mean of 1.37\,ms per call and less than 0.1\% of the agent loop. This report details the mechanism, the four-layer isolation stack, and the design choices that make the swap path ultra-low-latency.
\end{abstract}


\section{Introduction}

An AI agent is an IO-dominated, bursty loop. It reasons for seconds, emits a tool call that executes in milliseconds, then waits again. In a representative bare-metal Claude Code run (headless, GLM-5.4, Claude Code 2.1.335)~\cite{claude}, the turn totaled 54.61\,s: LLM calls consumed 54.31\,s, while exclusive tool execution consumed only 0.30\,s, or 0.5\% of the turn. A single Python source-file read or write took 1.1--1.3\,ms.

Existing stateful sandbox systems~\cite{firecracker} still provision isolation per session or per resumed VM. When an agent call arrives, the platform restores a memory snapshot, resumes the guest OS, executes a command for $\sim$1.3\,ms, and snapshots the VM back to disk. Published reference figures are $\sim$570\,ms on E2B~\cite{e2b} and $<500$\,ms on Agent Substrate~\cite{substrate} per resume-to-first-command transition; we use these as public reference points and do not re-benchmark them here. The architectural problem is clear: a resume path hundreds of times longer than the actual work turns the CPU/memory slot into a state-swapping device, not an execution device.

This report argues that the correct primitive is the \emph{\tinyVM}, a stateless hardware-isolated execution slot, and presents \Sandswap{} to pool and rotate tinyVMs at millisecond granularity~\cite{sandswap,blog}. The key idea is simple: keep the machine clean and resident; swap the disk, not the VM. The agent's persistent state lives in \SandFS, an external directory tree mounted through virtio-fs only for the execution window. Between calls, the \tinyVM{} has no mounted filesystem, no agent process, and no residual kernel state from the previous tenant.

\paragraph{Contributions.}
\begin{enumerate}[leftmargin=1.5em]
  \item \textbf{The tinyVM abstraction.} We define a \tinyVM{} as a stateless, hardware-isolated execution slot---not a smaller microVM---with a custom-hardened kernel, a PID 1 \Warden{}, and a single-\SandFS{} invariant enforced at multiple points.
  \item \textbf{Sandswap mechanism.} We describe the resident \tinyVM{} pool, Instant \SandFS{} Hot-Swap via virtio-fs, \Warden{} lifecycle, asynchronous zero-residue reclamation, and the distributed keep-alive routing design.
  \item \textbf{Evidence and security.} We report the bare-metal Claude Code trace, swap-path latency, the four-layer isolation stack, and the design choices behind the ultra-low-latency path.
\end{enumerate}

\section{The tinyVM Abstraction}

\begin{definition}
A \emph{\tinyVM}~\cite{sandswap,blog} is a hardware-isolated execution slot with the following essential properties:
\begin{enumerate}[leftmargin=1.5em]
  \item \textbf{Clean execution slot at rest.} A \tinyVM{} consists of only a custom-hardened guest kernel plus a PID 1 \Warden. It has no baked-in root filesystem and, between leases, no mounted \SandFS, no agent process, no open file descriptor, no page, and no kernel object retaining a trace of the prior tenant.
  \item \textbf{Externalized persistent state.} The agent's entire persistent context is a \SandFS{} directory---its rootfs---mounted at execution time and unmounted after. The \tinyVM{} itself carries no session identity or persistent block device.
  \item \textbf{\Warden-governed lifecycle.} A \tinyVM{} is leased from a resident pool for an execution burst, then reclaimed. The PID 1 \Warden{} is the sole in-guest authority: it receives mount, exec, and swap commands over vsock, mounts the \SandFS, runs the agent's command, and participates in the asynchronous clearing chain that scrubs state before the next tenant.
  \item \textbf{One-\SandFS{} invariant with multiple enforcement points.} One \tinyVM{} holds at most one agent's \SandFS{} at a time; the invariant is enforced at cluster placement, node lease, the \Warden's mount gate, and chroot inside the guest. The per-node sandlot drives the swap in a strict order; if swap-out cannot be proven complete, the \tinyVM{} is destroyed rather than reused.
  \item \textbf{Non-legacy isolation boundary.} A \tinyVM{} runs a complete, custom-hardened Linux kernel under KVM~\cite{howitworks} for system-call compatibility and multi-core execution, but it does not carry a persistent virtual block device, a full device-emulation stack, or snapshot/suspend machinery. The purpose-built VMM (\sandvmm) exposes only a virtio-fs allow-dir and a vsock control surface.
\end{enumerate}
\end{definition}

A \tinyVM{} is \emph{not} ``a smaller traditional virtual machine.'' It is a stateless execution slot whose natural time unit is milliseconds and whose persistent in-VM state at rest is zero.

\begin{table}[H]
\centering
\small
\begin{tabular}{p{0.22\linewidth}p{0.34\linewidth}p{0.34\linewidth}}
\toprule
\textbf{Dimension} & \textbf{Stateful microVM} & \textbf{\tinyVM{} (\Sandswap)} \\
\midrule
Primary abstraction & Stateful miniature server & Stateless hardware-isolated execution slot \\
Lifecycle binding & Session-bound & Burst-bound; leased and reclaimed \\
Persistent disk & Virtual block device inside VM & External \SandFS{} (rootfs), hot-swapped via virtio-fs \\
Context preparation & Restore snapshot + resume VM & On-demand \SandFS{} mount (no VM resume) \\
Cold-start mechanism & Boot, snapshot restore, warm pool & Resident clean pool; mount only \\
State teardown & Snapshot to disk / GC / destroy & Async \SandFS{} unmount + zero-residue scrub \\
Idle cost & Wall-clock session time & Execution time only \\
Multi-tenancy & One agent per VM (overcommit) & Many agents time-shared per VM \\
\bottomrule
\end{tabular}
\caption{Stateful microVM versus \tinyVM.}
\label{tab:stateful-vs-tinyvm}
\end{table}

\section{\Sandswap{} Architecture}

\subsection{Architectural Design Principle: Persist Everything; Snapshot Nothing}

LLM thinking or reasoning time is typically seconds, often tens of seconds or longer, whereas a tool execution result could be persisted at millisecond granularity. This asymmetry is the basis of \Sandswap's first architectural design principle: \emph{everything should be persisted; do not rely on in-memory state snapshots}. Durable state belongs in \SandFS{}---the agent's rootfs---not in guest RAM. Because persistence is fast and external, it supports rollback, redo, and replay of task execution, while allowing \SandFS{} to be safely swapped into and out of a \tinyVM. The \tinyVM{} itself remains stateless, and no VM memory image needs to be serialized, restored, or maintained across idle LLM turns. This principle is what makes compute--disk decoupling possible: the disk is the durable state, the \tinyVM{} is only the execution instant. The remaining architectural principles are documented in the \Sandswap{} architecture documentation~\cite{howitworks}.

\subsection{Resident \tinyVM{} Pool}

Each sandlot maintains a pool of \texttt{CLEAN} \tinyVM{}s: kernel-booted and \Warden-initialized, with no \SandFS{} mounted and no agent process. A request leases a \texttt{CLEAN} \tinyVM; the \Warden{} mounts the \SandFS{} via virtio-fs and the \tinyVM{} enters \texttt{IN USE}. On release or lease expiry, the \Warden{} performs an asynchronous swap-out and the \tinyVM{} returns to \texttt{CLEAN}. Boot is removed from the critical path entirely: the per-request work is a bind-mount and a process spawn, not a VM resume.

\subsection{Instant \SandFS{} Hot-Swap}

\SandFS{} is the agent's rootfs: a directory (local or shared) containing workspace, home, and installed packages. It is bind-mounted through a virtio-fs allow-dir. There is no image copy, no snapshot deserialization, and no guest boot. The virtio-fs device is created once per \tinyVM; its \texttt{allowed\_dirs} filter exposes exactly the active \SandFS{} under a per-generation alias and answers uniform \texttt{ENOENT} for anything off-list; host-side lookups use \texttt{openat2(RESOLVE\_IN\_ROOT)} with \texttt{O\_NOFOLLOW}. The allow-list is swapped via \sandvmm{} ($\sim$0.2\,ms), and the guest cannot influence it.

\begin{itemize}[leftmargin=1.5em]
  \item Warm gateway E2E P95 (sticky-lease hit): 0.88--0.96\,ms across single-node and distributed topologies~\cite{bench}.
  \item Cold gateway E2E P95 (first mount after swap-out): 1.99--2.19\,ms~\cite{bench}.
  \item Real Claude Code \Sandswap-layer overhead: 8.2\,ms total across six sandbox calls, mean 1.37\,ms per call~\cite{claude}.
  \item Asynchronous swap-out (off the response path): $\sim$3.1\,ms~\cite{sandswap}.
\end{itemize}

\subsection{\Warden{} Lifecycle and Zero-Residue Reclamation}

The PID 1 \Warden{} is the sole in-guest authority~\cite{isolation}. It receives mount, exec, and swap commands over vsock, enforces a single-mount gate, executes the agent's command, and owns the reclamation chain: kill the process tree, unmount every mount, drop caches, and sweep kernel objects and dead sockets before the \tinyVM{} returns to \texttt{CLEAN}. The \Warden{} hardens itself at boot (\texttt{PR\_SET\_DUMPABLE=0}, execute bits cleared on its own image) and accepts control connections only from the host CID (2); vsockguard, a host-side eBPF program, admits only the sandlot identity on the \Warden{} port. The central invariant is \emph{one \SandFS{} per \tinyVM}, enforced at cluster placement, node lease, the \Warden's mount gate, and chroot; the per-node sandlot drives the swap in strict order (filter before mount, stale mount out before filter swap, guest unmount before filter clear). If swap-out cannot be proven complete, the \tinyVM{} is destroyed and never reused. A scrubbed \tinyVM{} is memory-indistinguishable from a freshly booted one with respect to the next tenant's visibility.

\subsection{High-Frequency Rotation and Flexible Long-Running Support}

Because per-lease cost is a mount rather than a boot or resume, one \tinyVM{} can sustain up to 183 reuses per second under ideal paced conditions; under realistic request-arrival traffic models, the effective reuse rate is roughly 50--100 agent reuses per second~\cite{load}. The density advantage comes from eliminating residency and full-VM swapping, not merely from shrinking memory footprint.

\paragraph{Flexible long-running support.}
For longer tasks, \Sandswap{} also supports running background tasks for whatever duration is needed alongside synchronous tool calls.

\subsection{Distributed Routing, Keep-Alive Connections, and Sticky Window}

Large deployments use multiple gateways and multiple sandlots~\cite{sandswap,howitworks}. The connection topology is fixed and kept alive: a sandlot maintains a keep-alive connection to exactly one gateway; a gateway may have keep-alive connections to many sandlots; and a sandlot may maintain keep-alive connections to multiple tinyVMs. Because these links are persistent rather than per-call, a request does not pay connection-establishment overhead on the common path.

An owner-aware, etcd-driven DNS layer resolves the gateway address for a given agent or \SandFS, so requests normally land on the node that already owns the lease. Whether a \SandFS{} switches to or from a \tinyVM{} is governed by the sticky window: if the interval between calls stays within the configured window (default 3\,ms, configurable down to 1\,ms), the \SandFS{} remains attached to the same \tinyVM{} and the call is warm; when the interval exceeds the window, the \SandFS{} is swapped out and the next call pays the cold remount path. Only on an exception---lease expiry, ownership change, or node failure---does the request switch to another gateway or sandlot. This separates connection liveness from \SandFS{} mount state: keep-alive links remove per-call connection setup, while the sticky window determines whether a remount is required.

\section{Why the Overhead Is Ultra-Low}

\subsection{The Swap Path Is the Critical Path}

\begin{table}[H]
\centering
\small
\begin{tabular}{lcccc}
\toprule
\textbf{Path (gateway E2E P95)} & \textbf{HTTP single} & \textbf{HTTP distributed} & \textbf{MCP single} & \textbf{MCP distributed} \\
\midrule
Warm (sticky lease hit) & 0.88\,ms & 0.89\,ms & 0.95\,ms & 0.96\,ms \\
Cold (mount + exec) & 1.99\,ms & 2.19\,ms & 2.09\,ms & 2.09\,ms \\
\bottomrule
\end{tabular}
\caption{Bare-metal gateway E2E P95 latency across topologies~\cite{bench}.}
\label{tab:microbench}
\end{table}

The cold--warm delta ($\sim$1.1--1.3\,ms) is the virtio-fs bind-mount cost, not a boot or snapshot restore. The warm path stays below 1\,ms through the full gateway $\rightarrow$ sandlot $\rightarrow$ \Warden{} stack. In steady state, the gateway authenticates from a local in-memory copy and the lease lifecycle is served from a local watch cache; etcd records ownership and placement only, with zero writes per execution cycle~\cite{bench}.

\subsection{Why Stateful Resume Is Hundreds of Times Longer}

\begin{table}[H]
\centering
\small
\begin{tabular}{p{0.28\linewidth}p{0.25\linewidth}p{0.14\linewidth}p{0.20\linewidth}}
\toprule
\textbf{Sandbox / system} & \textbf{Overhead per tool-call} & \textbf{Actual work} & \textbf{Ratio} \\
\midrule
E2B~\cite{e2b} & $\sim$570\,ms & 1.3\,ms & $\sim$438$\times$ \\
Agent Substrate~\cite{substrate} & $<500$\,ms & 1.3\,ms & $<{\sim}385\times$ \\
\Sandswap{} (Claude Code, bare-metal)~\cite{claude} & mean 1.37\,ms & 1.3\,ms & $\sim$1.05$\times$ \\
\bottomrule
\end{tabular}
\caption{Published reference resume figures versus \Sandswap{}'s bare-metal Claude Code path. E2B and Agent Substrate are reference data only; this report does not re-benchmark them.}
\label{tab:resume-gap}
\end{table}

A stateful microVM resume restores memory snapshot, resumes the guest OS, runs 1.3\,ms of work, and snapshots back to disk. \Sandswap{} never resumes a VM: it mounts the agent's \SandFS{} into a resident \tinyVM, runs 1.3\,ms of work, and asynchronously swaps the filesystem out. Using the published reference bounds~\cite{e2b,substrate}, \Sandswap's mean 1.37\,ms \Sandswap-layer path is up to $\sim$416$\times$ faster than E2B's $\sim$570\,ms path and up to $\sim$365$\times$ faster than a 500\,ms upper bound for Agent Substrate---hence the order-of-magnitude ``$\sim$400$\times$ faster'' characterization.

\subsection{Design Choices Behind the Latency}

\begin{itemize}[leftmargin=1.5em]
  \item \textbf{Pre-booted resident pool.} Kernel boot and \Warden{} initialization happen before any agent arrives; no image pull, rootfs bake, or snapshot restore is on the request path.
  \item \textbf{External rootfs, not in-VM disk.} \SandFS{} is a directory (local or shared) bind-mounted through virtio-fs; the guest never needs a persistent virtual block device.
  \item \textbf{Asynchronous swap-out.} Unmount and scrub run off the response path, so the completing request pays only the mount/exec path.
  \item \textbf{Sticky window and keep-alive connections.} Repeated calls from the same agent hit the warm path; persistent keep-alive links avoid per-call connection setup, and the sticky window keeps the \SandFS{} attached until the call interval exceeds the configured threshold (default 3\,ms, configurable down to 1\,ms); above it, the \SandFS{} is remounted and the cold path applies.
  \item \textbf{CPU pinning and minimal devices.} Each \tinyVM{} owns one whole physical core with its SMT sibling; vCPU, vhost, and virtiofs threads stay on that core. \sandvmm{} exposes only virtio-fs and vsock~\cite{bench}.
  \item \textbf{No control-plane writes in steady state.} The lease lifecycle is served from local watch caches; etcd is for ownership and placement only.
  \item \textbf{File-operation shortcut.} \texttt{file\_read}/\texttt{file\_write} and similar file-class operations do not spawn a shell; they go through the file API path directly, so their overhead is shorter than a shell command~\cite{claude}.
\end{itemize}

\section{The Claude Code Real Task}

Table~\ref{tab:claude-turn} and Table~\ref{tab:claude-tool} summarize the bare-metal Claude Code run from \texttt{examples/claude-code/README.md}~\cite{claude}. The task asks the agent to read \texttt{TASK.md}, inspect the sandbox, run failing unit tests, locate two bugs, rewrite \texttt{core.py}, pass the test suite, and commit. Across seven turns, LLM reasoning accounts for 54.31\,s (99.5\%) of the 54.61\,s turn, whereas exclusive tool execution accounts for only 0.30\,s (0.5\%); the pure \Sandswap-layer overhead across the six sandbox calls totals only 8.2\,ms.

\begin{table}[H]
\centering
\small
\begin{tabular}{c p{0.18\linewidth} p{0.20\linewidth} p{0.40\linewidth}}
\toprule
\textbf{Turn} & \textbf{LLM Thinking Time} & \textbf{Tool Call Time} & \textbf{Sandbox / Tool Action} \\
\midrule
1 & 3.57\,s & 0.029\,s (29\,ms) & Read the local task file \texttt{TASK.md} \\
2 & 2.19\,s & 0.012\,s (12\,ms) & Query available sandboxes (\texttt{list\_sandfs}) \\
3 & 2.55\,s & 0.095\,s (95\,ms) & Inspect the directory and run failing unit tests \\
4 & 2.03\,s & 0.016\,s (16\,ms) & Read \texttt{core.py} and test source in parallel \\
5 & 23.08\,s & 0.010\,s (10\,ms) & Locate two bugs and rewrite \texttt{core.py} \\
6 & 3.04\,s & 0.143\,s (143\,ms) & All tests pass + automatic Git commit \\
7 & 17.85\,s & (no tool call) & Summarize the task and output the final report \\
\midrule
\textbf{Total (54.61\,s)} & \textbf{54.31\,s (99.5\%)} & \textbf{0.30\,s (0.5\%)} & \textbf{Pure Sandswap-layer overhead totals only 8.2\,ms} \\
\bottomrule
\end{tabular}
\caption{Bare-metal Claude Code coding task breakdown: LLM reasoning dominates wall-clock time, while tool execution and \Sandswap{} swap overhead are millisecond-scale~\cite{claude}.}
\label{tab:claude-turn}
\end{table}

\begin{table}[H]
\centering
\footnotesize
\setlength{\tabcolsep}{4pt}
\begin{tabular}{p{0.27\linewidth} p{0.10\linewidth} p{0.15\linewidth} p{0.14\linewidth} p{0.20\linewidth}}
\toprule
\textbf{Sandbox Call} & \textbf{Total} & \textbf{\cnum{1} Claude Code $\leftrightarrow$ Sandswap} & \textbf{\cnum{2} Sandswap Overhead} & \textbf{\cnum{3} Actual Command Execution} \\
\midrule
1. Query sandbox (\texttt{list\_sandfs}) & 12.0\,ms & 12.0\,ms (not split) & --- & --- \\
2. Inspect + run failing tests (\texttt{shell+git+python...}) & 95.0\,ms & 7.4\,ms & 3.2\,ms & 84.3\,ms (run unittest) \\
3. Read source (\texttt{file\_read core.py}) & 9.0\,ms & 6.9\,ms & 0.8\,ms & 1.3\,ms (direct disk read) \\
4. Read tests (\texttt{file\_read test\_calc.py}) & 7.0\,ms & 5.5\,ms & 0.3\,ms & 1.1\,ms (direct disk read) \\
5. Write fix (\texttt{file\_write core.py}) & 10.0\,ms & 8.0\,ms & 0.7\,ms & 1.3\,ms (direct disk write) \\
6. Full tests + Git commit (\texttt{shell+python+git...}) & 143.0\,ms & 10.4\,ms & 3.2\,ms & 129.5\,ms (test + commit) \\
\midrule
\textbf{Call Total} & \textbf{276.0\,ms} & \textbf{$\sim$38.2\,ms} & \textbf{8.2\,ms} & \textbf{217.5\,ms} \\
\bottomrule
\end{tabular}
\caption{Claude Code bare-metal tool execution, by layer~\cite{claude}. Total = \cnum{1} Claude Code $\leftrightarrow$ Sandswap + \cnum{2} Sandswap overhead + \cnum{3} command execution.}
\label{tab:claude-tool}
\end{table}

\noindent\textbf{Notes on Table~\ref{tab:claude-tool}:}
\begin{itemize}[leftmargin=1.5em, nosep]
  \item \texttt{execute}'s \cnum{2} includes the exec floor (2.6\,ms \texttt{sh -c :} median of 30, mount + fork/execve + shell start); file tools spawn no process---their warden I/O is \cnum{3}, exec floor 0.
  \item The \cnum{1} Claude Code $\leftrightarrow$ \Sandswap{} hop pays a fresh MCP connection per call (TCP + TLS handshake + initialize); on a kept-alive connection it is $\sim$0.5\,ms (see \texttt{docs/benchmark})~\cite{bench}.
\end{itemize}

\paragraph{What the numbers say.}
Even eliminating \Sandswap's \Sandswap-layer overhead entirely would shorten the agent loop by less than 0.1\%; the bottleneck is LLM inference (54.31\,s LLM calls versus 0.30\,s exclusive tool execution). Yet in infrastructure terms, reducing context preparation from hundreds of milliseconds of full-VM resume to a mean 1.37\,ms is what makes high-density pooling possible. At hundreds of milliseconds per call, a single CPU/memory slot serves only a few isolated tool calls per second; at a mean 1.37\,ms, it can sustain up to 183 reuses per second under ideal pacing and roughly 50--100 agent reuses per second under realistic traffic~\cite{load}. File-class operations such as \texttt{file\_read}/\texttt{file\_write} do not spawn a shell; they go through the file API path directly, which is why their overhead is shorter than a shell command.

\FloatBarrier

\section{Four-Layer Isolation}

Statelessness does not weaken isolation; it makes the security invariant easier to enforce. \Sandswap{} composes four layers from the inside out, each written as if the ones inside it may fail; Table~\ref{tab:isolation} summarizes the stack~\cite{isolation,sandswap}.

\begin{table}[H]
\centering
\small
\begin{tabular}{p{0.20\linewidth}p{0.39\linewidth}p{0.35\linewidth}}
\toprule
\textbf{Layer} & \textbf{Mechanism} & \textbf{Security role} \\
\midrule
\textbf{1. In-tinyVM} & \Warden{} (PID 1) + custom-hardened guest kernel. Chroot/mount stack rooted at the active \SandFS{}; per-exec fence (\texttt{setsid}, \texttt{NO\_NEW\_PRIVS}, capability drop, seccomp deny-list); \Warden{} self-hardening; hardened kernel underneath. & What a guest process can \emph{name}: paths above the active \SandFS{} are unreachable; even a fully hostile agent cannot reach the \Warden{} or escape the mount root. \\
\textbf{2. Per tinyVM} & \sandvmm{} (VMM). Single virtio-fs device; \texttt{allowed\_dirs} filter exposes only the active \SandFS{} under a per-generation alias; uniform \texttt{ENOENT} off-list; \texttt{openat2(RESOLVE\_IN\_ROOT)} + \texttt{O\_NOFOLLOW}. & What \emph{exists} for the guest at all: sibling tenants are \texttt{ENOENT}; even a compromised VMM is bounded by the traverse-only share root and 128-bit derived names. \\
\textbf{3. Per node daemon} & \texttt{sandlot} (\texttt{exec}/\texttt{prov}). Strictly ordered swap (one \SandFS{} $\leftrightarrow$ one \tinyVM{}); four-level invariant; storage-plane derived volume names from a seed never exposed to \sandvmm. & The swap boundary: a VM is reused only after swap-out is proven complete; failed proof forces VM destruction; a compromised VMM cannot enumerate sibling volumes. \\
\textbf{4. The machine} & Host. Mount flags (\texttt{nosuid},\texttt{nodev}); per-owner device nodes; closed \texttt{DevicePolicy}; vsockguard eBPF program admitting only the sandlot on the \Warden{} port; nftables tenant network baseline; service-identity split. & What no component can weaken from inside: mount flags, device ownership, the tenant network baseline, and the service identities that gate the \Warden{} port. \\
\bottomrule
\end{tabular}
\caption{Four-layer isolation stack, organized from the inside out. Each layer is written as if the ones inside it may fail; no single layer subsumes another.}
\label{tab:isolation}
\end{table}

The layers close different questions: Layer~1 bounds what a guest process can name; Layer~2 bounds what exists for it at all; Layer~3 binds one \SandFS{} to one \tinyVM{} through a strictly ordered swap; Layer~4 holds the host controls that no in-VM or per-VM component can weaken. The guest kernel is the trust root under the swap: it executes every in-VM clear, so build-time shrinking removes user namespaces, KVM, BPF, io\_uring, and other attack surfaces; runtime posture sets \texttt{max\_user\_namespaces=0}; and per-exec fencing applies the seccomp deny-list and minimal capabilities. The \Warden{} is the only process that can mount a \SandFS{} and exec a command; \sandvmm{} exposes no block device.

\paragraph{\SandFS{} modes and capability posture.}
\Sandswap{} supports two \SandFS{} execution modes with distinct capability envelopes. In \emph{overlay} mode---the serving mode for agent execution---the capability set is empty ($\varnothing$), the bounding set is empty, and every exec runs with \texttt{NO\_NEW\_PRIVS} and the shared 82-syscall seccomp deny-list; the rootfs is mounted read-only and overlay is a kernel mount property, not a permission bit~\cite{howitworks}. In \emph{flat} mode---used for template construction---the process carries a minimal set of 10 capabilities to allow package installation and rootfs preparation. The mode is derived from the identity record of the \SandFS{} and is never probed from agent-writable storage. This separation ensures that the common agent execution path runs with zero effective capabilities, while template authoring retains only the capabilities needed to build a \SandFS{}.

The central invariant is \emph{one \SandFS{} per \tinyVM}, enforced at cluster placement, node lease, the \Warden's mount gate, and chroot inside the guest. The reclamation chain ensures zero residue: no process, no open fd, no page, and no kernel object from the previous tenant. If swap-out cannot be proven complete, the \tinyVM{} is destroyed and a fresh one boots instead of being reused.

\section{Discussion and Limitations}

\begin{itemize}[leftmargin=1.5em]
  \item The warm-path advantage depends on the call interval staying below the sticky window (default 3\,ms, configurable down to 1\,ms); above the window, the \SandFS{} is remounted and the cold path applies.
  \item virtio-fs constrains \SandFS{} to a directory tree; agents requiring block-device semantics fall outside the current model.
  \item \textbf{Flexible long-running support.} For longer tasks, \Sandswap{} also supports running background tasks for whatever duration is needed alongside synchronous tool calls.
  \item \textbf{Future work: one-shot \tinyVM{} destruction.} For workloads that demand absolute security isolation, \Sandswap{} plans to support destroying a \tinyVM{} after a single use instead of returning it to the pool. This is distinct from the fail-closed path, where a VM is already destroyed if swap-out cannot be proven complete. Because a \tinyVM{} is extremely lightweight---only a hardened kernel plus PID 1 \Warden---the pool can be replenished asynchronously to keep capacity stable, so continuous destruction of used \tinyVM{}s does not perturb steady-state availability or the millisecond-scale swap path.
\end{itemize}

\section{Conclusion}

The microVM~\cite{firecracker} was a breakthrough for serverless functions, but for AI agents it is the wrong primitive when it turns a 1.3\,ms file operation into a hundreds-of-milliseconds VM wake-up. \Sandswap's \tinyVM{} pooling reduces the same context-preparation step to a mean 1.37\,ms \Sandswap-layer overhead---8.2\,ms across six sandbox calls in a bare-metal Claude Code loop~\cite{claude}---by never resuming a VM at all. A \tinyVM{} is a stateless, hardware-isolated execution slot: a custom-hardened Linux kernel governed by a PID 1 \Warden, pooled clean, hot-swapped with \SandFS{} in under 1\,ms on the warm path, and reclaimed asynchronously in $\sim$3\,ms. For longer tasks, \Sandswap{} also supports running background tasks for whatever duration is needed alongside synchronous tool calls. For workloads that do not need live processes preserved across idle LLM turns---just fast, strongly isolated filesystem persistence without paying an idle CPU/memory tax---compute--disk decoupling changes the unit economics decisively: up to 183 reuses/s per \tinyVM{} under ideal conditions, roughly 50--100 agent reuses/s under realistic traffic~\cite{load}, and elimination of 99\% full-VM swap waste. The \tinyVM{} is not a smaller microVM; it is the first VM defined by absence at rest---no task, no disk, no state---only the execution instant.

\section*{Author Information}

Chaoyi Huang is an independent researcher and the original author of \Sandswap{} - the \tinyVM{}-based AI agent sandbox. He has worked in the cloud computing industry for more than 10 years and contributed to innovative memory overcommit technology. As the first chief architect, he designed Huawei Cloud IEF, which became the code base of the open-source CNCF project KubeEdge. He also worked as a system architect of Huawei Cloud IaaS/FusionSphere and contributed to open-source projects including OCI, Kubernetes NFD, and OpenStack. In addition, he worked in the telecommunications industry for 10 years.

Gangyi Luo is a senior software architect at China Mobile (Suzhou) Software Technology Co., Ltd. He received his Master's degree in computer science in 2014 from Nanjing University. His current research interests include cloud computing, cloud native, and edge computing.

\end{document}